\documentclass[conference]{IEEEtran}
\IEEEoverridecommandlockouts
\newcommand{\ph}[1]{}
\usepackage{cite}
\usepackage{balance}
\usepackage{amsmath,amssymb,amsfonts}
\usepackage{algorithmic}
\usepackage{algorithm}
\usepackage{textcomp}
\usepackage{xcolor}
\usepackage{booktabs}
\usepackage{multirow}
\usepackage{subfigure}
\usepackage{enumitem}
\usepackage{url}
\usepackage{soul}
\usepackage{graphicx}

\newtheorem{theorem}{\textbf{{Theorem}}}

\newtheorem{corollary}{\bf Corollary}

\newtheorem{proposition}{\textbf{{Proposition}}}

\makeatletter
\g@addto@macro\normalsize{%
 \setlength\abovedisplayskip{2pt}
 \setlength\belowdisplayskip{2pt}
 \setlength\abovedisplayshortskip{2pt}
 \setlength\belowdisplayshortskip{2pt}
}
\usepackage{titlesec}
\titlespacing{\section}{0pt}{2pt}{0pt}

\newcommand{\dinh}[1]{}

\def\BibTeX{{\rm B\kern-.05em{\sc i\kern-.025em b}\kern-.08em
    T\kern-.1667em\lower.7ex\hbox{E}\kern-.125emX}}

\begin{document}

\title{\Huge SemPose-Fi: Label-Free Cross-Environment Wi-Fi Pose Estimation via Semantic CSI Transmission}

\author{
\IEEEauthorblockN{Phuc Hong Nguyen$^1$, Toan Gian$^1$ and Van-Dinh Nguyen$^{2,*}$}
\IEEEauthorblockA{\it $^1$College of Engineering \& Computer Science, VinUniversity, Vietnam \\
     $^2$School of Computer Science and Statistics, Trinity College Dublin,  Ireland\\
    E-mails: \{23phuc.nh, toan.gd\}@vinuni.edu.vn, dinh.nguyen@tcd.ie. $^*$Corresponding author
}
\thanks{This work was supported by the VinUniversity project CECS.UNI.2026.DA012.}
\vspace{-12pt}
}

\maketitle

\begin{abstract} 
Cross-environment Wi-Fi human pose estimation (HPE) remains challenging because site-dependent wireless propagation causes severe domain shifts, typically requiring costly target-site data collection and retraining. We present SemPose-Fi, a label-free framework that reframes cross-environment HPE as semantic channel state information (CSI) transmission over an edge--server architecture. The key principle is to \emph{separate what changes and transmit what matters}: dual vector-quantized representations disentangle environment-specific propagation from transferable pose semantics, transmitting only compact semantic codeword indices while keeping environment information local. At unseen sites, Test-Time Vector-Quantization Co-Adaptation (TTVQ-A) adapts lightweight edge-side networks and codebooks using only unlabeled target CSI, without target pose annotations or calibration hardware, while server-side pose decoding remains frozen. We theoretically bound cross-environment error through semantic disentanglement and characterize when semantic-only transmission preserves pose accuracy. Across three protocols, SemPose-Fi consistently outperforms existing approaches, achieving $266.4$\,mm MPJPE with zero target-site labels and only $0.49$\,M parameters, reducing MPJPE by 25\% in the unseen target environment (E04) ($12\%$ on average across four held-out environments). It further achieves a {$213\times$} measured wire payload reduction, remains robust to channel errors ($\mathrm{BER}\le 0.2$) with graceful degradation up to $\mathrm{BER}=0.5$, and runs at $146$\,fps on a Raspberry~Pi~4. A real 24.6-km edge--server link validates communication efficiency over a wide-area network.
\end{abstract}

\begin{IEEEkeywords}
Human pose estimation, semantic communications, Wi-Fi sensing, zero-shot domain adaptation.
\end{IEEEkeywords}

\section{Introduction}
\label{sec:intro}
\begin{figure}[t]
  \centering
  \includegraphics[width=0.98\linewidth]{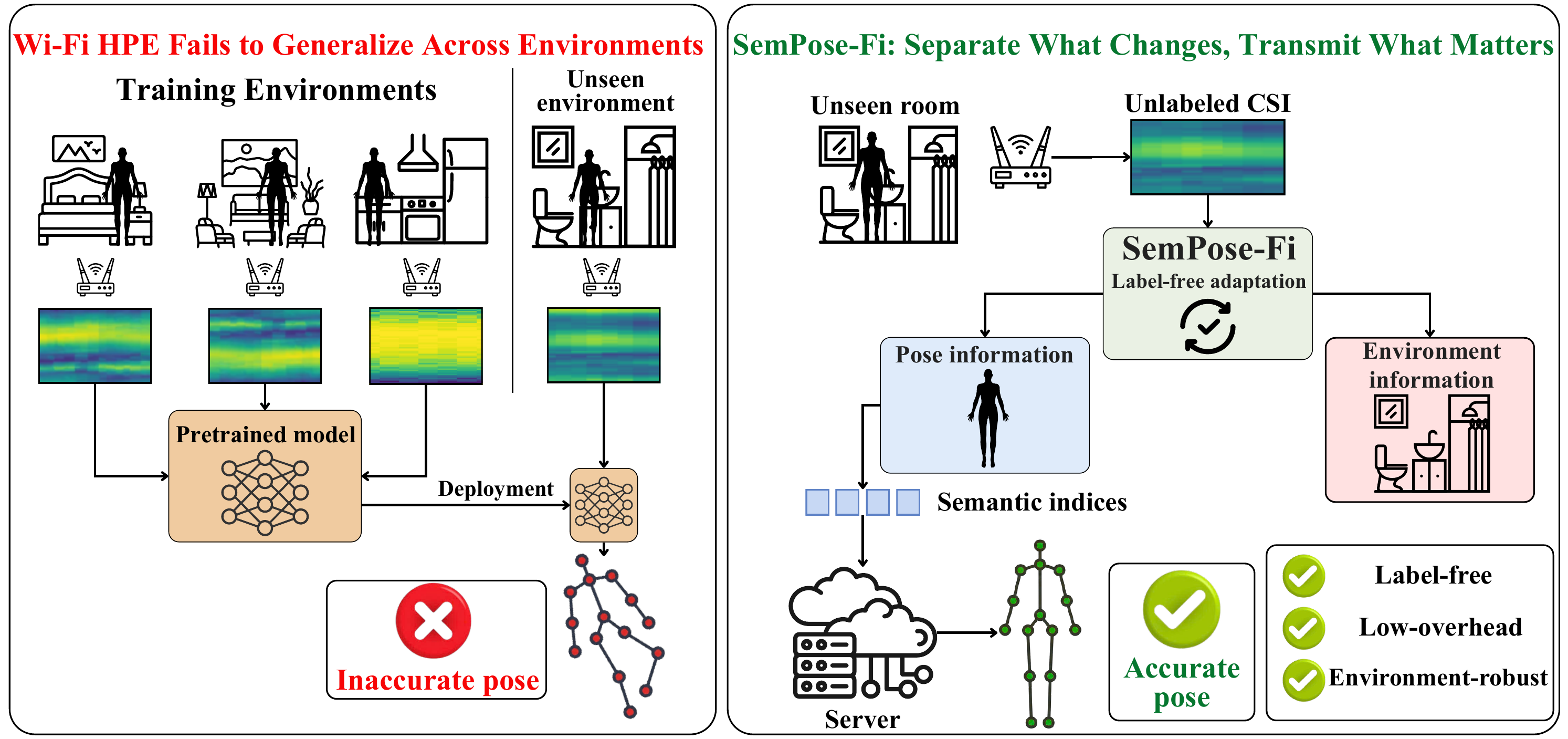}
  \caption{The cross-environment Wi-Fi sensing problem. A model trained across multiple environments (left) often fails in an unseen environment. \textbf{SemPose-Fi} (right) adapts to the unseen environment without labels while keeping raw CSI on-device.}
  \label{fig:intro}\vspace{-15pt}
\end{figure}

Commodity Wi-Fi transceivers enable privacy-preserving human sensing by estimating 3D human poses from channel state information (CSI)~\cite{mmfi,wipose,dtpose}. In deployment, sensing edge devices stream CSI to an inference server over a constrained uplink, making the size and channel robustness of the transmitted representation as important as pose-estimation accuracy. Yet the same pose recorded in two different environments produces markedly different CSI (Fig.~\ref{fig:intro}, left): a model trained in one room often fails in another even for identical poses, a phenomenon that the OctoNet benchmark~\cite{octonet} attributes to Wi-Fi's environmental entanglement. This raises a fundamental question: \textit{How can Wi-Fi sensing separate environmental variation and transmit only transferable pose semantics?}

The root cause is coordinate overfitting~\cite{perceptalign}: the channel $\boldsymbol{H}$ depends jointly on the human state~$h$ and the deployment configuration~$v$ (geometry, multipath, and hardware), whereas supervision depends only on~$h$. Consequently, a model minimizing prediction error is free to memorize site-specific shortcuts and fails to generalize across environments. Existing remedies are poorly suited to practical label-free deployment: they either require {joint source--target retraining}~\cite{adapose}, calibration hardware at every new site~\cite{perceptalign}, or learning environment-invariant features for coarse-grained recognition tasks~\cite{personinwifi,zhang2021privacy}. Consequently, existing methods largely treat CSI as a monolithic representation, rather than explicitly separating transferable human semantics from environment-specific propagation effects.

Our key insight is to cast cross-environment Wi-Fi sensing as a semantic communication problem: transmit only the task-relevant semantic information that is transferable across environments, while keeping environment-specific propagation local to the device. This jointly addresses communication efficiency, label-free adaptation, and robustness to environmental shifts.

\textbf{SemPose-Fi} realizes this principle with dual VQ codebooks: a shared semantic codebook carries transferable pose information over the uplink, while a local environment codebook captures site-specific propagation on-device. Crucially, quantizing $\mathcal{C}_e$ is not merely for compression: unlike continuous disentanglement, discrete $\mathcal{C}_e$ provides an EMA-adaptable interface for target re-anchoring (replacing $\mathcal{C}_e$ with a continuous representation increases post-adaptation mean per-joint position error (MPJPE) by $58$\,mm). TTVQ-A then performs unsupervised test-time adaptation using only unlabeled target CSI.

The main contributions of this work are summarized as follows:
\begin{enumerate}
\item \textbf{Communication-efficient semantic CSI transmission.}
{SemPose-Fi transmits only compact semantic codeword indices while keeping $\mathcal{C}_e$ and raw CSI on-device, achieving a {$213\times$} measured wire payload reduction ($419\times$ theoretical bit packing) for split inference.}

\item \textbf{Theoretical guarantees for semantic transmission and generalization.}
We establish a cross-environment error bound through semantic--environment
disentanglement, show that quantization limits environment-specific information
leakage, and characterize the excess pose-estimation risk incurred by
transmitting only semantic codes.

\item \textbf{Label-free cross-environment adaptation.}
We develop TTVQ-A to jointly adapt the lightweight edge encoder and VQ
codebooks using unlabeled target CSI while keeping the server-side pose
decoder frozen. This enables deployment in unseen environments without
target pose annotations, calibration hardware, or raw CSI transmission.

\item \textbf{Robust and lightweight deployment.}
We validate semantic--environment disentanglement through controlled
code-swapping experiments and enhance transmission robustness through
learned index correction. SemPose-Fi maintains robust performance under
practical bit error rates ($\mathrm{BER}\leq 0.2$) and supports real-time
inference on resource-constrained edge devices.
\end{enumerate}

On MM-Fi~\cite{mmfi}, SemPose-Fi achieves the lowest MPJPE across all three protocols with zero target pose labels and only $0.49$\,M parameters, reducing MPJPE by $25\%$ on E04 and $12\%$ on average across four environments. It runs locally at $146$\,fps on a Raspberry~Pi~4, while a 24.6-km WAN deployment demonstrates a wire payload of $193$\,B/frame ($213\times$ reduction) at $10$\,fps.

\section{Related Work}
\label{sec:related}

\noindent\textbf{Wi-Fi-based 3D HPE.}
Wi-Fi-based human pose estimation (HPE) recovers 3D poses from commodity CSI using frequency-domain features, Transformers, meta-learning, and lightweight designs~\cite{wipose,densepose,dtpose,metafi,hpeli}. DensePose-from-Wi-Fi~\cite{densepose} first quantified the degradation under cross-layout deployment, and DT-Pose~\cite{dtpose} established the MM-Fi benchmark. Yet these methods optimize accuracy within a single environment, overlooking cross-environment generalization and the communication constraints of deployment.

\noindent\noindent\textbf{Cross-environment adaptation.}
Recent works explicitly address environment shift through domain alignment, geometry-aware modeling, and graph-based regularization~\cite{adapose,perceptalign,dinn,graphposefi}. AdaPose~\cite{adapose} {jointly retrains on source and target CSI}, PerceptAlign~\cite{perceptalign} relies on checkerboard calibration hardware at each deployment site, and DINN~\cite{dinn} focuses on subject adaptation rather than environment adaptation. GraphPose-Fi~\cite{graphposefi} improves cross-scene robustness through graph-based regularization but remains a static model without a test-time adaptation mechanism. These methods relax different assumptions but still incur per-site costs associated with source-coupled retraining or hardware calibration. To our knowledge, no existing method combines label-free test-time adaptation with deployment without calibration hardware and local retention of raw CSI.

\noindent\textbf{Semantic-environment disentanglement.}
Disentangling human semantics from environment-specific propagation is an effective strategy for improving Wi-Fi sensing robustness, via adversarial, contrastive, self-supervised, or architectural designs~\cite{personinwifi,zhang2021privacy,wiadg,dahar,genfi,capc,arcfi,autosen,gesfi,glsda,unifi,wiflow}. These methods share two limitations: the representations remain continuous (neither communication-efficient nor suited to semantic transmission and test-time adaptation), and disentanglement is typically assumed rather than explicitly verified. By contrast, SemPose-Fi couples semantic compression with a discrete environment codebook that acts as an EMA-adaptable interface, tightens leakage via quantization, and is causally validated by a label-free swap test.

\noindent\textbf{Vector-quantized representations.}
Vector quantization (VQ) learns compact discrete latent representations. In Wi-Fi sensing, it has mainly been used for CSI compression for bandwidth-constrained recognition~\cite{efficientfi,tinysense}, while in vision and speech, multi-codebook designs target generation, neural audio coding, and perceptual disentanglement~\cite{dualvq,soundstream,polyak2021}, and recent theory suggests shared codebooks aid cross-domain generalization~\cite{ddg}. These target compression or perceptual learning, not transferable semantics for cross-environment sensing. SemPose-Fi instead uses transferability-aware dual codebooks for communication-efficient semantic CSI transmission and label-free adaptation.

\section{The SemPose-Fi Framework}\label{sec:design}
\begin{figure*}[t]
  \centering
  \includegraphics[width=0.9\linewidth]{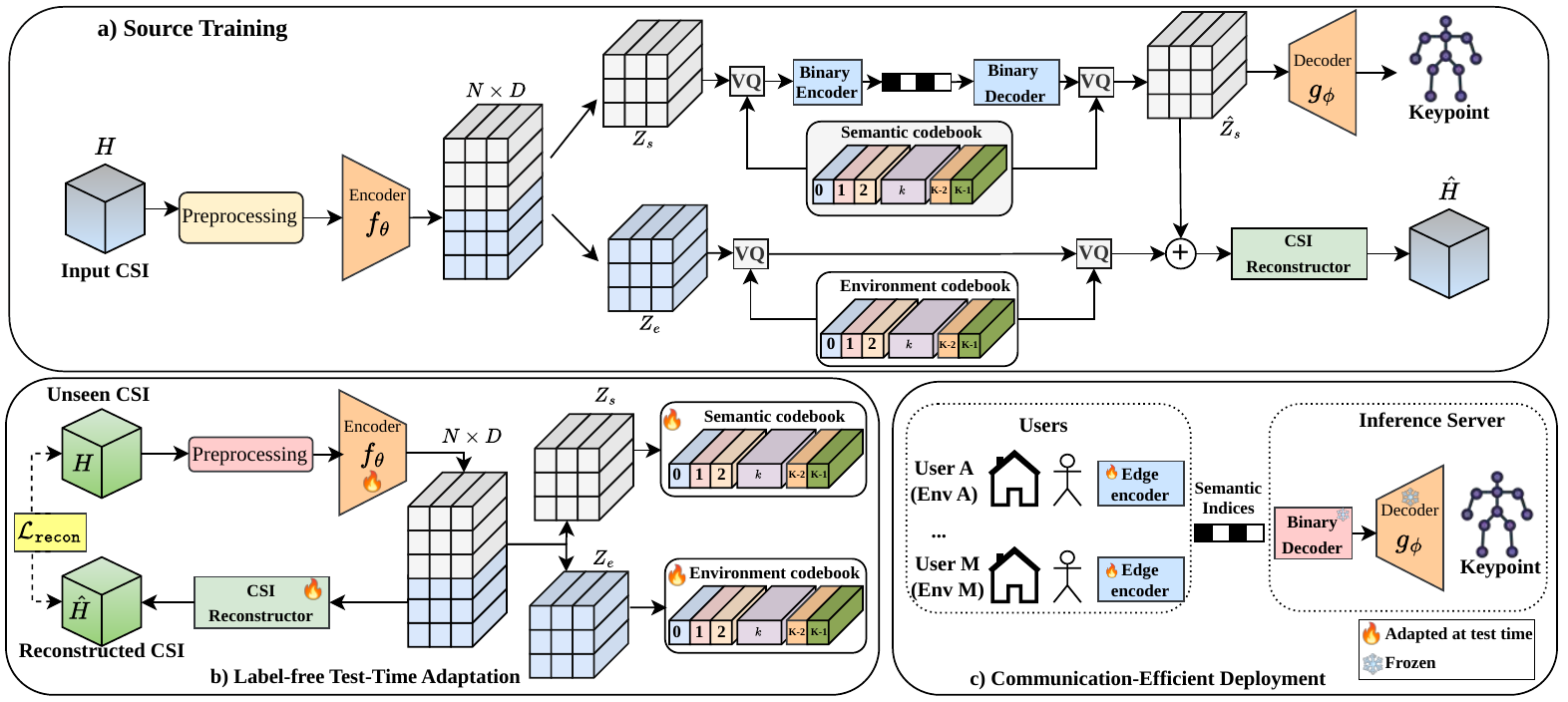}
\caption{\textbf{SemPose-Fi architecture.} (a) During joint training, CSI is disentangled into semantic ($\boldsymbol{Z}_s$) and environment ($\boldsymbol{Z}_e$) representations using dual VQ codebooks, and only semantic codeword indices are transmitted for pose estimation. (b) Test-time VQ co-adaptation updates the model using unlabeled target-site CSI. (c) At deployment, multiple edge users transmit compact semantic representations to a shared inference server for 3D HPE.}
  \label{fig:arch}
\end{figure*}

Fig.~\ref{fig:arch} illustrates the SemPose-Fi framework. A shared encoder $f_\theta$ extracts semantic and environment representations, $\boldsymbol{Z}_s$ and $\boldsymbol{Z}_e$, from preprocessed CSI, which are independently quantized by dual VQ codebooks. Only semantic indices are transmitted to the server for pose estimation, with an IndexCorrector mitigating channel errors, while raw CSI and environment representations remain on-device. A CSI reconstruction branch leverages both codebooks to preserve complementary information and enable label-free adaptation to unseen environments.

\subsection{Problem Statement}
\label{subsec:problem}
Let $\boldsymbol{H}\in\mathbb{R}^{C\times F\times T}$ denote a preprocessed CSI frame ($C$ channels, $F$ subcarriers, and $T$ timestamps), and $\boldsymbol{y}\in\mathbb{R}^{J\times3}$ denote the corresponding 3D human pose. We consider a cross-environment Wi-Fi sensing setting where labeled CSI--pose pairs {(with source action labels)} are available from one or more source environments, whereas only unlabeled CSI is available in an unseen target environment. The CSI preprocessing pipeline, including phase calibration and amplitude normalization, is described in Section~\ref{subsec:encoder}. Following PerceptAlign~\cite{perceptalign}, the CSI channel can be expressed as $\boldsymbol{H}=\mathcal{F}(h,v)$, where $h$ denotes the human state and $v$ denotes the environment-specific propagation. Although source and target environments share the same sensing task, they differ in $v$, resulting in severe cross-environment domain shifts.

Our goal is to minimize the target-environment pose estimation error under two practical deployment constraints: (C1)~\textit{label-free adaptation}, under which no target-site pose annotations are available, and (C2)~\textit{communication-efficient semantic CSI transmission}, where only compact semantic codeword indices are transmitted over the uplink while the environment-specific representation and raw CSI remain on the edge device. Formally, we seek to minimize
\begin{equation}
  \min_{\theta,\phi}\ R_{\mathrm{T}}=
  \mathbb{E}_{(\boldsymbol{H},\boldsymbol{y})\sim\mathcal{D}_{\mathrm{T}}}
  \big[\mathrm{MPJPE}\big(g_\phi(\boldsymbol{Z}_s),\boldsymbol{y}\big)\big]
  \label{eq:problem}
\end{equation}
where $R_{\mathrm{T}}$ is the expected risk under the target data distribution $\mathcal{D}_{\mathrm{T}}$; $\theta$ and $\phi$ are the encoder and pose-head parameters, respectively; $g_\phi$ is the pose head mapping the transferable semantic representation $\boldsymbol{Z}_s$ to a 3D pose; and MPJPE is the mean per-joint position error. Together, these constraints motivate learning a representation that disentangles transferable pose semantics from site-specific
propagation, which SemPose-Fi realizes through dual VQ codebooks and semantic CSI transmission.

\subsection{CSI Encoder} \label{subsec:encoder}
The pipeline transforms raw CSI into encoder-ready features and then into the two latent branches.

\noindent\textbf{CSI preprocessing.} Each raw CSI frame undergoes phase calibration and amplitude normalization. Specifically, we unwrap the phase along subcarriers, remove carrier frequency offset (CFO) and sampling frequency offset (SFO) drift using a per-antenna linear fit, encode the detrended phase as $(\cos\phi,\sin\phi)$, and z-score normalize the amplitude. The resulting representation forms the encoder input $\boldsymbol{H}\in\mathbb{R}^{C\times F\times T}$.\vspace{3pt}

\noindent\textbf{CSI encoding.}
Given the preprocessed CSI frame $\boldsymbol{H}$, the CSIEncoder extracts a compact latent token sequence $\boldsymbol{Z}=f_{\theta}(\boldsymbol{H})\in\mathbb{R}^{N\times D}$ where $N$ and $D$ denote the number of latent tokens and their feature dimension, respectively. The encoder comprises three convolutional blocks:
\begin{align}
  \boldsymbol{F}_1 &= \mathrm{BN}(\mathrm{GELU}(\mathrm{Conv}_{3\times3}^{C\to D/2}(\boldsymbol{H})))\\
  \boldsymbol{F}_2 &= \mathrm{BN}(\mathrm{GELU}(\mathrm{Conv}_{3\times3,\downarrow2}^{D/2\to D/2}(\boldsymbol{F}_1)))\\
  \boldsymbol{F}_3 &= \mathrm{BN}(\mathrm{GELU}(\mathrm{Conv}_{3\times3,\downarrow2}^{D/2\to D}(\boldsymbol{F}_2)))\\
  \boldsymbol{Z} &= \mathrm{reshape}(\boldsymbol{F}_3) \in\mathbb{R}^{N\times D}
\end{align}
with two stride-2 downsampling operations, reducing the original $F\times T$ CSI grid to $N=\lceil F/4\rceil\times\lceil T/4\rceil$ latent tokens. The latent representation is subsequently split channel-wise into a semantic branch $\boldsymbol{Z}_s$ and an environment branch $\boldsymbol{Z}_e$, \textit{i.e.} $\boldsymbol{Z}=[\boldsymbol{Z}_s;\boldsymbol{Z}_e],$ where both branches have dimensions $\mathbb{R}^{N\times D/2}$.\vspace{3pt}

\subsection{Dual Vector-Quantized Codebooks}\label{subsec:vq}
The semantic and environment latent tokens are independently quantized using two exponential moving average (EMA) codebooks, $\mathcal{C}_s$ and $\mathcal{C}_e$, each mapping a continuous token to its nearest codeword. For token $n$ and branch $b\in\{s,e\}$, the codeword index and quantized representation are given by
\begin{equation}
i_{b,n}=\arg\min_k \|\boldsymbol{z}_{b,n}-\boldsymbol{c}_{b,k}\|_2,\qquad
\boldsymbol{z}_{b,n}^q=\boldsymbol{c}_{b,i_{b,n}}.
\end{equation}
Each codebook contains \(K\) codewords of dimension \(D/2\) and is updated via EMA. $\mathcal{C}_s$ captures transferable pose information and forms the transmitted
representation, and $\mathcal{C}_e$ captures site-specific propagation and is never transmitted. A single global $\mathcal{C}_e$ is learned across source environments
during training. The site-specific specialization occurs during deployment, where TTVQ-A re-initializes and adapts $\mathcal{C}_e$ on unlabeled target CSI alone, without sharing raw CSI or labels.

\subsection{Semantic CSI Transmission}\label{subsec:jscc}

The dual-codebook design enables semantic CSI transmission: only semantic indices are transmitted over the uplink, while the environment representation and raw CSI stay on the edge device. To model practical wireless transmission, we simulate the uplink channel using a binary symmetric channel (BSC) with bit-error rate $p$, following EfficientFi~\cite{efficientfi} and TinySense~\cite{tinysense}. The transmitted semantic indices $I_s$ are corrupted to $\hat{I}_s$. An \textbf{IndexCorrector} (a shallow Transformer with $L_c=2$ layers, a hidden dimension of $d=64$, and $H_c=4$ attention heads) predicts the most likely semantic codeword indices before pose estimation. During training, a straight-through soft/hard estimator preserves end-to-end differentiability.

\textbf{Communication efficiency.}
Each semantic codeword index requires $\lceil\log_2 K\rceil$ bits.
Consequently, transmitting $N$ semantic tokens incurs a payload of
$N\lceil\log_2 K\rceil$ bits, compared with $32CFT$ bits for a raw float32 CSI
frame, yielding a compression ratio of
\begin{equation}
\eta=\frac{32CFT}{N\lceil\log_2 K\rceil}.
\label{eq:cr}
\end{equation}
The end-to-end inference pipeline is
\begin{equation}
\begin{aligned}
  \boldsymbol{H} &= \mathrm{Pre}(\tilde{\boldsymbol{H}}),\qquad
  [\boldsymbol{Z}_s;\boldsymbol{Z}_e]=f_\theta(\boldsymbol{H}),\\
  \hat{\boldsymbol{y}} &= g_\phi\big(\boldsymbol{Z}_s^q\big)\in\mathbb{R}^{J\times3},\\
  \hat{\boldsymbol{H}} &= R_\psi\big([\boldsymbol{Z}_s^q;\boldsymbol{Z}_e^q]\big)\in\mathbb{R}^{C\times F\times T}
\end{aligned}
  \label{eq:forward}
\end{equation}
where $\mathrm{Pre}$ denotes CSI preprocessing and  $R_\psi$ denotes the \textbf{CSIReconstructor}. At deployment, the IndexCorrector recovers the transmitted indices before the PoseHead. We note that feeding both codes to $R_\psi$ keeps either branch from collapsing.

\subsection{Training Objective} \label{subsec:loss}
The encoder, dual VQ codebooks, IndexCorrector, PoseHead, and CSIReconstructor are trained jointly with the following objective:
\begin{align}
  \mathcal{L} =\, & \mathcal{L}_\mathrm{pose}
    + \lambda_\mathrm{vq}\mathcal{L}_\mathrm{vq}
    + \lambda_\mathrm{recon}\mathcal{L}_\mathrm{recon}\nonumber\\
    & + \lambda_\mathrm{corr}\mathcal{L}_\mathrm{corr} 
     + \lambda_\mathrm{diff}\mathcal{L}_\mathrm{diff}
    + \lambda_\mathrm{ct}\mathcal{L}_\mathrm{ct}\label{eq:loss}
\end{align}
where the loss weights are specified in Section~\ref{subsec:setup}.

\noindent\textbf{Pose and representation learning.}
$\mathcal{L}_\mathrm{pose}$ is the MPJPE loss between the predicted and
ground-truth 3D joints. $\mathcal{L}_\mathrm{vq}$ is the standard VQ commitment
loss (with commitment weight $\beta$) applied to both codebooks.
The CSI reconstruction loss is defined as
$\mathcal{L}_\mathrm{recon}=\frac{1}{CFT}\lVert\boldsymbol{H}-\hat{\boldsymbol{H}}\rVert_F^2$, where $\hat{\boldsymbol{H}}=R_\psi([\boldsymbol{Z}_s^q;\boldsymbol{Z}_e^q])$. Joint reconstruction forces both codebooks to preserve complementary CSI information, preventing branch collapse.

\noindent\textbf{Semantic--environment disentanglement.} To prevent redundancy between codebooks, we apply a batch orthogonality loss on token-pooled quantized codes $\bar{\boldsymbol{Z}}_s^q $ and $\bar{\boldsymbol{Z}}_e^q \in \mathbb{R}^{B\times(D/2)}$ (centered and $\ell_2$-normalized per feature):
\begin{equation}
  {\mathcal{L}_\mathrm{diff} = \frac{1}{(D/2)^2}
    \big\|\bar{\boldsymbol{Z}}_s^{q\top}\bar{\boldsymbol{Z}}_e^q\big\|_F^2.}
\end{equation}
This loss encourages {$\boldsymbol Z_s^q$ and $\boldsymbol Z_e^q$} to occupy orthogonal
latent subspaces.

The semantic representation is further regularized by a supervised pairwise
margin loss:
\begin{IEEEeqnarray}{lCr}
  \mathcal{L}_\mathrm{ct} =  \frac{1}{|\mathcal{P}|}\!\!\sum_{(i,j)\in\mathcal{P}}\!\! d(i,j)  + \frac{1}{|\mathcal{N}|}\!\!\sum_{(i,j)\in\mathcal{N}}\!\! \max\!\big(0,\, m - d(i,j)\big)\label{eq:lct}\quad\,\,\,
\end{IEEEeqnarray}
where $d(i,j)$ is the Euclidean distance between the L2-normalized and mean-pooled semantic embeddings of samples $i,j$; $\mathcal{P}$ and $\mathcal{N}$ are the same- and different-action pairs; and $m$ is the margin. Conditioning only on action (not scene) labels makes $\boldsymbol{Z}_s$ scene-invariant yet action-discriminative. The action labels are used only during source training, and target-site TTVQ-A requires no action or pose labels.

\noindent\textbf{Channel robustness.} To train the semantic transmission path, the BSC is applied to the clean semantic indices $I_s$ at bit-error rate $p$, producing corrupted indices
$\hat I_s$. The IndexCorrector predicts the corresponding clean codeword indices and is optimized using the cross-entropy loss
\begin{equation}
\mathcal{L}_\mathrm{corr}
=\frac{1}{N}\sum_{n=1}^{N}
\mathrm{CE}\big(f_\mathrm{corr}(\hat I_s)_n, I_{s,n}\big)
\label{eq:lcorr}
\end{equation}
where $f_\mathrm{corr}$ is the IndexCorrector. It is clear that a straight-through estimator keeps the transmission path differentiable end-to-end.

\section{Label-Free Test-Time VQ Adaptation (TTVQ-A)}
\label{sec:ttvqa}

\subsection{TTVQ-A Algorithm}\label{subsec:ttvqa_algo}
\begin{algorithm}[t]
\caption{TTVQ-A: Test-Time VQ Co-Adaptation}
\label{alg:ttvqa}
\begin{algorithmic}[1]
\REQUIRE Pretrained model $\mathcal{M}=\{f_\theta,\mathcal{C}_s,\mathcal{C}_e,
R_\psi,g_\phi,f_{\mathrm{corr}}\}$,
unlabeled target CSI $\mathcal{D}^{\star}$,
warm-up epochs $N_w$, total epochs $T_{\mathrm{adapt}}$,
EMA decay $d_t$, learning rate $\eta$.
\STATE Freeze: $\mathcal{C}_s$ (completely), pose head, index corrector;
\STATE Trainable: encoder $f_\theta$, reconstructor, $\mathcal{C}_e$;
\FOR{$t=1$ \TO $N_w$} 
  \STATE $\mathcal{L} \leftarrow \mathcal{L}_\mathrm{recon}(f_\theta(\boldsymbol{H}^\star))$;
  \STATE Update $f_\theta$, reconstructor, $\mathcal{C}_e$ by gradient descent;
\ENDFOR
\STATE Unfreeze $\mathcal{C}_s$ (EMA-only, no gradients);
\FOR{$t=N_w+1$ \TO $T_\mathrm{adapt}$} 
  \STATE Forward $\boldsymbol{Z}_s^\star \leftarrow f_\theta(\boldsymbol{H}^\star)_{:,:D/2}$;
  \STATE EMA update: $\mathcal{C}_s \leftarrow d_t\cdot\mathcal{C}_s + (1-d_t)\cdot\boldsymbol{Z}_s^\star$;
  \STATE $\mathcal{L} \leftarrow \mathcal{L}_\mathrm{vq} + \mathcal{L}_\mathrm{recon} + {\mathcal{L}_\mathrm{diff}}$ (no pose labels);
  \STATE Update $f_\theta$, reconstructor, $\mathcal{C}_e$ by gradient descent;
\ENDFOR
\RETURN Adapted $\mathcal{M}$.
\end{algorithmic}
\end{algorithm}

The source-trained semantic codebook may not fully cover the target-site CSI manifold, yet adapting the encoder alone creates a mismatch between its outputs and the codebook, while freezing the codebook limits adaptation. TTVQ-A therefore jointly adapts the encoder, CSI reconstructor, and environment codebook using unlabeled target CSI, while gradually updating the semantic codebook via EMA (pose head and IndexCorrector frozen). Slow EMA updates mitigate semantic drift by gradually re-aligning $\mathcal{C}_s$ with the adapted latent representations while
preserving its transferable pose semantics.

Algorithm~\ref{alg:ttvqa} runs in two phases. During the warm-up phase ($t\le N_w$), $\mathcal{C}_s$ is frozen while the encoder, reconstructor, and environment codebook are optimized on the reconstruction objective, re-aligning encoder outputs with the source codebook. During the co-adaptation phase ($t>N_w$), $\mathcal{C}_s$ is updated by EMA (decay $d_t$) to track target statistics without altering its transferable semantics. A larger \(d_t\) yields slower but more stable codebook updates.

\subsection{Stability Analysis}
The co-adaptation stability is supported by reconstruction--pose gradient alignment, encouraged by disentanglement, and bounded EMA tracking error under bounded centroid drift. During Phase~2, the semantic codebook is updated according to $c_{t+1}=d_t c_t+(1-d_t)m_t$ with $d_t\le d<1$, where $c_t$ denotes the semantic codebook centroid and $m_t=\boldsymbol{Z}_s^\star(\theta_t)$ denotes the target semantic token centroid.
\begin{proposition}[\bf Bounded-drift stability]\label{pro1}
If the per-step centroid drift is bounded, \textit{i.e.}, $\|m_{t+1}-m_t\|\le B$, then the lag
$e_t=c_t-m_t$ obeys
\begin{equation}
  \|e_{t+1}\|\le d\|e_t\|+B,\qquad
  \|e_t\|\le d^{\,t}\|e_0\|+\frac{B}{1-d}
\end{equation}
where $d_t\le d<1$. If $B\rightarrow0$ as the reconstruction loss decreases, then $\|e_t\|\rightarrow0$, implying exact codebook re-anchoring.
\end{proposition}

\textit{Proof:} Since $e_{t+1}=d_t c_t+(1-d_t)m_t-m_{t+1}=d_t e_t+(m_t-m_{t+1})$, we obtain $\|e_{t+1}\|\le d\|e_t\|+B$ and {unrolling} the recursion yields the stated bound. The bounded-drift assumption holds whenever encoder features and gradients stay bounded. The ablation study, shown in Table~\ref{tab:ttvqa_modes} shortly, confirms that only joint co-adaptation drives centroid drift toward zero. Thus, EMA updates provide a bounded-error tracking mechanism: as the encoder converges, $\mathcal{C}_s$ re-anchors to the target manifold while aiming to preserve transferability.

\subsection{Swap-Test Diagnostic}
\label{subsec:swapgap}
To verify that the dual codebooks capture semantic and environment information as intended, we introduce a label-free causal swap test. Given two samples from different environments, indexed by 1 and 2, we reconstruct sample~$1$ using its semantic representation and the environment representation of sample~$2$: $\hat{\boldsymbol{H}} = {R_\psi([\boldsymbol{Z}_{s,1}^q;\boldsymbol{Z}_{e,2}^q])}$, and compute the amplitude normalized mean squared error (NMSE) gap: $\Delta_\mathrm{swap} = \mathrm{NMSE}(\hat{\boldsymbol{H}}_\mathrm{amp}, \boldsymbol{H}_{1,\mathrm{amp}}) - \mathrm{NMSE}(\hat{\boldsymbol{H}}_\mathrm{amp}, \boldsymbol{H}_{2,\mathrm{amp}}).$

We use amplitude NMSE because CSI amplitude is particularly sensitive to environment-specific multipath (\textit{e.g.} attenuation, reflections and room geometry), whereas the detrended phase is largely compensated for carrier and sampling frequency offsets and mainly encodes motion. A positive $\Delta_\mathrm{swap}$ thus indicates the reconstruction shifts toward sample~2's environment, causal evidence that $\mathcal{C}_e$ encodes site-specific propagation while $\mathcal{C}_s$ remains largely environment-invariant. Unlike static tools such as t-SNE, the swap test perturbs one branch while fixing the other, providing functional evidence of disentanglement. This measures representation quality, not adaptation gain, which also depends on the domain shift.

\section{Theoretical Analysis}\label{sec:theory}
We theoretically characterize how semantic--environment disentanglement bounds cross-environment error and how semantic-only transmission enables communication-efficient pose estimation. The stability of test-time adaptation is analyzed in Section~\ref{sec:ttvqa}.

\subsection{Setup and Assumptions}
Let $e\in\{\mathrm{S},\mathrm{T}\}$ denote the source and target environments, with data $(\boldsymbol H,\boldsymbol y)\sim\mathcal D_e$. Let $\boldsymbol s=Q_s(f_\theta(\boldsymbol H))\in\mathcal S$ denote the quantized semantic code, where $|\mathcal S|=K^N$. Since the environment codebook $\mathcal C_e$ is re-initialized per site and never transmitted (Algorithm~\ref{alg:ttvqa}), cross-environment transfer is entirely carried by the semantic path.

We consider the deployed predictor
$g:\mathcal S\rightarrow\mathbb R^{J\times3}$ acting on $\boldsymbol s$, with risk
$R_e(g)=\mathbb E_{\mathcal D_e} \left[\ell(g(\boldsymbol s),\boldsymbol y)\right],$
where $\ell$ denotes the per-frame MPJPE and $\pi_e(\boldsymbol{y})$ denotes the marginal distribution of 3D poses in environment $e\in\{\mathrm{S},\mathrm{T}\}$, inducing a shift in the pose marginal distributions $\mathrm{TV}(\pi_{\mathrm S},\pi_{\mathrm T})\ge 0$, which is expected to be small under matched actions. We assume \textbf{bounded error}: $\ell(g(\boldsymbol s),\boldsymbol y)\in[0,M]$, since poses lie in a bounded capture volume.

\subsection{Cross-Environment Generalization Analysis}
If the semantic representation captures only pose information and is invariant to environment-specific propagation, a model trained in one environment should
generalize to another. We formalize this below.

Let $P_e(\cdot|\boldsymbol y)$ denote the conditional distribution of the semantic code given pose $\boldsymbol y$ in environment $e\in\{\mathrm S,\mathrm T\}$, and let TV denote the total variation distance. We define the \textbf{semantic leakage} as
\begin{equation}
  \Lambda=\mathbb{E}_{\boldsymbol{y}\sim{\pi_{\mathrm{T}}}}\big[\mathrm{TV}\big(P_{\mathrm{S}}(\cdot\mid\boldsymbol{y}),P_{\mathrm{T}}(\cdot\mid\boldsymbol{y})\big)\big].
  \label{eq:leakage}
\end{equation}

\begin{theorem}[\bf Disentanglement bound]\label{theo1}
Under a bounded error $\ell\in[0,M]$, for every predictor $g$,
\begin{equation}
\begin{aligned}
  R_{\mathrm{T}}(g) &\le R_{\mathrm{S}}(g){+M\,\mathrm{TV}(\pi_{\mathrm S},\pi_{\mathrm T})}+M\,\Lambda \\
  &\le R_{\mathrm{S}}(g){+M\,\mathrm{TV}(\pi_{\mathrm S},\pi_{\mathrm T})}+M\sqrt{\tfrac12\,D_{\mathrm{env}}}
\end{aligned}
  \label{eq:gapbound}
\end{equation}
where $D_{\mathrm{env}}=\mathbb{E}_{\boldsymbol{y}\sim{\pi_{\mathrm{T}}}}\,\mathrm{KL}\big(P_{\mathrm{S}}(\cdot\mid\boldsymbol{y})\,\|\,P_{\mathrm{T}}(\cdot\mid\boldsymbol{y})\big)$.
When $\pi_{\mathrm S}=\pi_{\mathrm T}$ and $D_{\mathrm{env}}=0$ (identical joint distributions $\mu_{\mathrm S}=\mu_{\mathrm T}$, \textit{i.e.}, $\boldsymbol s\perp e\mid\boldsymbol y$), we have $R_{\mathrm T}(g)=R_{\mathrm S}(g)$.
\end{theorem}

\textit{Proof:} For bounded $\ell\in[0,M]$, $R_{\mathrm T}-R_{\mathrm S}\le M\,\mathrm{TV}(\mu_{\mathrm S},\mu_{\mathrm T})$~\cite{mansour}, where $\mu_e(\boldsymbol s,\boldsymbol y)=\pi_e(\boldsymbol y)P_e(\boldsymbol s\mid\boldsymbol y)$. By the triangle inequality, $|\pi_{\mathrm S}P_{\mathrm S}-\pi_{\mathrm T}P_{\mathrm T}|\le |\pi_{\mathrm S}-\pi_{\mathrm T}|P_{\mathrm S}+\pi_{\mathrm T}|P_{\mathrm S}-P_{\mathrm T}|$, giving $\mathrm{TV}(\mu_{\mathrm S},\mu_{\mathrm T})\le \mathrm{TV}(\pi_{\mathrm S},\pi_{\mathrm T})+\Lambda$ (equality if $\pi_{\mathrm S}=\pi_{\mathrm T}$). By
Pinsker's and Jensen's inequalities under $\mathbb E_{\boldsymbol y\sim\pi_{\mathrm{T}}}$, it follows that $\Lambda\le\mathbb E_{\boldsymbol y}\!\sqrt{\tfrac12\,\mathrm{KL}}\le\sqrt{\tfrac12 D_{\mathrm{env}}}$.

Theorem~1 shows that the cross-environment risk gap is bounded by the pose marginal shift and semantic leakage. Perfect disentanglement eliminates the leakage term and, under matched pose marginals, closes the generalization gap, motivating the explicit semantic--environment separation in SemPose-Fi.

Semantic CSI transmission further quantizes the semantic representation using a shared VQ codebook. The following result shows that quantization can only improve transferability.
\begin{corollary}[Quantization tightens the bound]\label{cor:quant}
Let $\boldsymbol{z}=f_\theta(\boldsymbol{H})$ denote the continuous encoder
feature and $\boldsymbol{s}=Q_s(\boldsymbol{z})$ its nearest-codeword
quantization. Then, for every pose $\boldsymbol{y}$,
\begin{multline}
  \mathrm{TV}\big(P_{\mathrm{S},\boldsymbol{s}}(\cdot\mid\boldsymbol{y}),P_{\mathrm{T},\boldsymbol{s}}(\cdot\mid\boldsymbol{y})\big) \\
  \le \mathrm{TV}\big(P_{\mathrm{S},\boldsymbol{z}}(\cdot\mid\boldsymbol{y}),P_{\mathrm{T},\boldsymbol{z}}(\cdot\mid\boldsymbol{y})\big)
\end{multline}
which implies $\Lambda_{\boldsymbol{s}}\le\Lambda_{\boldsymbol{z}}$. Hence,
the cross-environment risk bound in Theorem~\ref{theo1} is never larger for the discrete
semantic code than for the continuous feature from which it is derived. \end{corollary}

Since vector quantization is a deterministic map, the data-processing inequality for total variation ensures it cannot increase the distance between the two conditional laws and can only remove between-environment variation. This is the code-space analogue of the discretization effect established for domain
generalization by DDG~\cite{ddg}. Semantic quantization therefore preserves or improves cross-environment transferability.

\subsection{Semantic Communication Analysis}
We next show that transmitting only semantic codewords is both
communication-efficient and pose-preserving.

\begin{theorem}[\bf Semantic transmission guarantee]\label{theo2}
Transmitting the semantic indices costs $B=N\lceil\log_2K\rceil$ bits per frame, yielding a compression ratio
$\eta=32CFT/B$ with respect to the raw CSI frame (cf.\ Eq.~\eqref{eq:cr}).
Under the squared joint-position loss $R^{\mathrm{sq}}_{\mathrm T}(g)=\mathbb{E}_{\mathcal{D}_{\mathrm T}}\|\boldsymbol{y}-g(\cdot)\|_F^2$ (\textit{e.g.} whose normalized root $\sqrt{R^{\mathrm{sq}}_{\mathrm T}/J}$ upper-bounds MPJPE via Jensen's inequality), let $g^\star_{\boldsymbol{s}}(\boldsymbol{s})
=\mathbb{E}[\boldsymbol{y}|\boldsymbol{s}]$ and $
g^\star_{\boldsymbol{s}\boldsymbol{u}}
(\boldsymbol{s},\boldsymbol{u})
=\mathbb{E}[\boldsymbol{y}|\boldsymbol{s},\boldsymbol{u}]$ denote the Bayes-optimal pose predictors without and with the environment code $\boldsymbol{u}$.
The excess squared risk incurred by discarding the environment code is
\begin{align}
{R^{\mathrm{sq}}_{\mathrm T}}(g^\star_{\boldsymbol{s}})
-
{R^{\mathrm{sq}}_{\mathrm T}}(g^\star_{\boldsymbol{s}\boldsymbol{u}})
&=
\mathbb E
\left\|
\mathbb E[\boldsymbol y|\boldsymbol s,\boldsymbol u]
-
\mathbb E[\boldsymbol y|\boldsymbol s]
\right\|_F^2\nonumber\\
&=: \Gamma_{\mathrm{pose|env}}\ge 0
\label{eq:ratefidelity}
\end{align}
which vanishes if and only if $\mathbb{E}[\boldsymbol{y}\mid\boldsymbol{s},\boldsymbol{u}]=\mathbb{E}[\boldsymbol{y}\mid\boldsymbol{s}]$ almost surely, and in particular when $\boldsymbol{y}\perp\boldsymbol{u}\mid\boldsymbol{s}$.
\end{theorem}

\textit{Proof:}
The compression ratio follows from Eq.~\eqref{eq:cr}. Since $\mathbb E[\boldsymbol y\mid\boldsymbol s]$ is the $L^2$ projection of
$\boldsymbol y$ onto $\sigma(\boldsymbol s)\subseteq\sigma(\boldsymbol s,\boldsymbol u)$,
the orthogonality principle for nested conditional expectations (a Pythagorean
decomposition) gives
$\mathbb E\|\boldsymbol y-\mathbb E[\boldsymbol y\mid\boldsymbol s]\|_F^2
=\mathbb E\|\boldsymbol y-\mathbb E[\boldsymbol y\mid\boldsymbol s,\boldsymbol u]\|_F^2
+\Gamma_{\mathrm{pose|env}}$, showing Eq.~\eqref{eq:ratefidelity}.

When the environment code carries no extra pose information ($\Gamma_{\mathrm{pose|env}}\approx0$), transmitting only semantic codewords attains compression $\eta$ with negligible accuracy loss. Together with Theorem~\ref{theo1}, this explains why semantic CSI transmission is both communication-efficient and environment-robust.


\section{Experiments}\label{sec:exp}

\subsection{Experimental Setup}
\label{subsec:setup}

\noindent\textbf{Dataset.} We evaluate on MM-Fi~\cite{mmfi}, which provides synchronized Wi-Fi CSI, mmWave, and RGB data across four environments (E01--E04), 40 subjects, and 27 actions. Following the DT-Pose~\cite{dtpose} cross-scene setting, we train on E01--E03 and evaluate on the unseen E04. We consider three protocols: P1 with 14 daily-life actions, P2 with 13 rehabilitation actions, and P3 with all 27 actions, containing 124{,}320, 115{,}440, and 239{,}760 training frames, respectively.

\noindent\textbf{Metrics.} We report MPJPE (mm, $\downarrow$), Procrustes-aligned PA-MPJPE
(mm, $\downarrow$), and PCK@50 (\%, $\uparrow$), the percentage of joints whose 3D localization error is within a threshold equal to 50\% of the right-hip-to-left-shoulder distance.

\noindent\textbf{Baselines.} We compare SemPose-Fi with Wi-Fi HPE methods DT-Pose~\cite{dtpose}, GraphPose-Fi~\cite{graphposefi}, MetaFi++~\cite{metafi}, HPE-Li~\cite{hpeli}, and AdaPose~\cite{adapose}. We also re-evaluate CSI compression methods TinySense~\cite{tinysense} and EfficientFi~\cite{efficientfi} under the same cross-scene setting.  Entropy-based test-time adaptation (TTA)~\cite{tent} relies on confident classifier outputs and is not directly applicable to regression. We therefore compare against
BN-Adapt~\cite{bnadapt}. TTVQ-A belongs to the self-supervised TTA family~\cite{ttt,tttmae,cotta}, but differs by co-adapting a discrete codebook with the encoder, rather than adapting only model weights.

\begin{table*}[t]
\caption{\textbf{Cross-scene pose estimation on MM-Fi across three protocols.} MPJPE is in mm ($\downarrow$) and PCK@50 in \% ($\uparrow$).
``Source'' denotes no adaptation, while ``Adapt'' denotes TTVQ-A with zero target pose labels. Results are the mean $\pm$ std.\ over three random seeds}
\label{tab:main}
\begin{center}
\renewcommand{\arraystretch}{1.1}
\setlength{\tabcolsep}{4pt}
\begin{tabular}{llcccccc}
\toprule
& & \multicolumn{2}{c}{\textbf{Protocol 1}} & \multicolumn{2}{c}{\textbf{Protocol 2}} & \multicolumn{2}{c}{\textbf{Protocol 3}} \\
\cmidrule(lr){3-4}\cmidrule(lr){5-6}\cmidrule(lr){7-8}
\textbf{Method} & \textbf{Adapt?} & \textbf{MPJPE} & \textbf{PCK@50} & \textbf{MPJPE} & \textbf{PCK@50} & \textbf{MPJPE} & \textbf{PCK@50} \\
\midrule
HPE-Li~\cite{hpeli}           & \texttimes & 381.1 {$\pm$} 4.2 & {28.8} {$\pm$} 0.9 & 378.2 {$\pm$} 3.8 & {28.1} {$\pm$} 1.1 & 388.4 {$\pm$} 4.5 & {27.3} {$\pm$} 0.8 \\
MetaFi++~\cite{metafi}        & \texttimes & 367.8 {$\pm$} 3.5 & {\underline{43.2}} {$\pm$} 0.7 & 360.2 {$\pm$} 3.1 & {\underline{34.1}} {$\pm$} 0.8 & 369.5 {$\pm$} 3.6 & {31.0} {$\pm$} 0.6 \\
TinySense~\cite{tinysense}    & \texttimes & 348.7 {$\pm$} 2.8 & {30.9} {$\pm$} 0.5 & 352.6 {$\pm$} 2.9 & {30.5} {$\pm$} 0.6 & 349.5 {$\pm$} 3.1 & {30.7} {$\pm$} 0.5 \\
DT-Pose~\cite{dtpose}         & \texttimes & 332.7 {$\pm$} 2.4 & {32.1} {$\pm$} 0.4 & 338.3 {$\pm$} 2.5 & {25.1} {$\pm$} 0.6 & 316.8 {$\pm$} 2.1 & {36.2} {$\pm$} 0.5 \\
GraphPose-Fi~\cite{graphposefi} & \texttimes & \underline{302.7} {$\pm$} 1.8 & {36.5} {$\pm$} 0.3 & 373.4 {$\pm$} 3.5 & {27.5} {$\pm$} 0.9 & 352.0 {$\pm$} 3.2 & {\underline{37.4}} {$\pm$} 0.7 \\
\midrule
SemPose-Fi (ours)             & \texttimes & 354.0 {$\pm$} 2.6 & {28.9} {$\pm$} 0.6 & 347.0 {$\pm$} 2.2 & {31.3} {$\pm$} 0.5 & 342.0 {$\pm$} 2.3 & {32.4} {$\pm$} 0.6 \\
\midrule
DT-Pose $+$ recon.\ TTA~\cite{dtpose} & \checkmark & 353.3 {$\pm$} 3.1 & {16.4} {$\pm$} 0.8 & 356.2 {$\pm$} 3.0 & {16.9} {$\pm$} 0.9 & 347.3 {$\pm$} 2.8 & {23.1} {$\pm$} 0.7 \\
SemPose-Fi (ours)             & \checkmark & \textbf{266.4} {$\pm$} 5.3 & {\textbf{59.7}} {$\pm$} 1.6 & \textbf{294.4} {$\pm$} 5.2 & {\textbf{47.3}} {$\pm$} 1.8 & \textbf{269.9} {$\pm$} 9.8 & {\textbf{57.6}} {$\pm$} 2.2 \\
\bottomrule
\end{tabular}
\end{center}
\end{table*}

\noindent\textbf{Implementation.} Each MM-Fi CSI frame contains $A{=}3$ receive antennas and is represented by $C{=}9$ channels ($A$ amplitude and $2A$ phase), $F{=}114$ subcarriers, and $T{=}10$ timestamps. The encoder produces $N{=}87$ tokens of dimension $D{=}128$, with $|\mathcal{C}_s|{=}|\mathcal{C}_e|{=}512$. The IndexCorrector uses a two-layer Transformer with dimension 64 and four attention heads. The full model has 493K trainable parameters, with 116.5K in the encoder. With the default configuration, each semantic index requires 9 bits, yielding \begin{equation} \eta= \frac{9\times114\times10\times32}{87\times9} \approx419\times \end{equation} compression over raw float32 CSI, consistent with Eq.~\eqref{eq:cr}. Unless otherwise specified, all loss weights are 1.0 except $\lambda_{\mathrm{ct}}{=}0.1$; the VQ commitment weight is $\beta{=}0.25$, EMA decay is $\rho{=}0.8$, and training BER is $p{=}0.05$. Models are trained from scratch for 25 epochs using AdamW (lr $3{\times}10^{-4}$, weight decay $10^{-4}$, batch size 32). TTVQ-A adapts on unlabeled target CSI using AdamW (lr $10^{-4}$) with the warm-up and EMA-decay schedule described in Section~\ref{sec:ttvqa}. All experiments are conducted on an NVIDIA RTX~4070.\footnote{{Code and pretrained checkpoints are available at \url{https://phucngvinuni.github.io/SemPose-Fi/}.}}

\noindent\textbf{Protocol and fairness.} TTVQ-A uses only unlabeled E04 CSI for adaptation, and pose labels are used solely for evaluation. Adapting on S31--S35 and testing on disjoint S36--S40 still reduces MPJPE from $335.3$ to $285.7$~mm, confirming transfer to unseen subjects. Moreover, MPJPE increases from $226$~mm under cross-subject shift to $363$~mm under joint environment--subject shift, highlighting environment shift as a major source of degradation.

\subsection{Cross-Environment HPE Performance}\label{subsec:main}

\begin{figure}[!ht]%
\centering
\subfigure[Accuracy--complexity trade-off]{%
\label{fig:sweeps-a}%
\includegraphics[width=0.88\columnwidth]{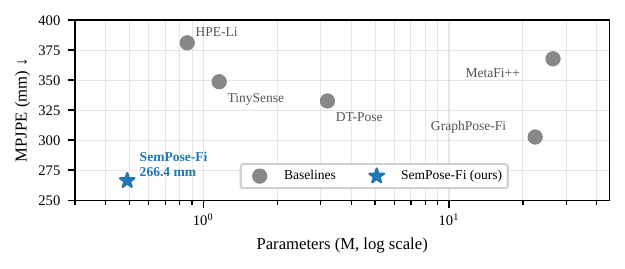}
}%
\hspace{-5pt}%
\subfigure[MPJPE and PCK@50 versus bit-error rate (BER)]{%
\label{fig:sweeps-b}%
\includegraphics[width=0.95\columnwidth]{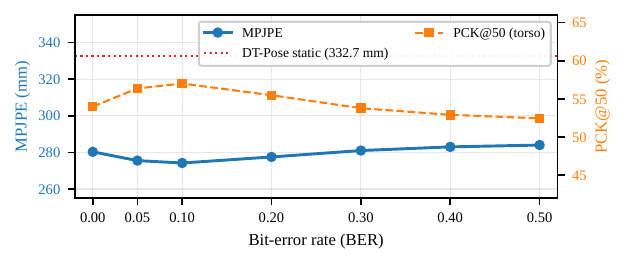}} 
\caption[]{\small \textbf{Protocol~1} analysis of model efficiency and communication robustness.}%
\label{fig:sweeps}%
\end{figure}

Table~\ref{tab:main} compares cross-environment HPE performance across all three protocols. Without target-site pose labels, TTVQ-A reduces SemPose-Fi's MPJPE from 354.0 to 266.4~mm on P1, 347.0 to 294.4~mm on P2, and 342.0 to 269.9~mm on P3, outperforming DT-Pose by \textbf{66}, \textbf{44}, and \textbf{47}~mm, respectively. It also consistently outperforms GraphPose-Fi, with a gain of up to \textbf{82}~mm on P3. These improvements are achieved with zero target-site pose labels and a substantially smaller model (see Fig.~\ref{fig:sweeps}(a)).

Generic adaptation or compression alone does not close the cross-environment gap. Reconstruction-based TTA applied to DT-Pose yields no improvement, while TinySense~\cite{tinysense}, which uses a single VQ codebook for CSI compression, achieves only 348.7~mm. In contrast, TTVQ-A reduces P1 MPJPE by $24.7\%$ through joint encoder--codebook co-adaptation, highlighting the importance of explicitly separating transferable semantics from environment-specific propagation. The Procrustes-aligned PA-MPJPE stays within $101$--$117$~mm across baselines and SemPose-Fi ($101.0$ vs.\ $103.9$~mm before and after adaptation on P1), whereas MPJPE improves markedly after adaptation. This suggests that a substantial portion of cross-environment error arises from environment-dependent global alignment rather than skeletal shape. The improvement is also reflected in PCK@50, which increases from {$28.9\%$ to $59.7\%$} on P1 and from {$31.3\%$ to $47.3\%$} on P2.

\noindent\textbf{Cross-environment robustness.} The standard split evaluates only E04 as the unseen target. To assess generalization across environments, Table~\ref{tab:crossenv} evaluates all four leave-one-environment-out splits of Protocol~1. TTVQ-A improves every split, reducing mean MPJPE from $256.0$ to $225.0$~mm ($-31.0$~mm, or $12.1\%$ across environments). The largest gain occurs on E04 {($-87.6$~mm, $24.7\%$), where the source model faces the largest cross-environment shift ($354.0$~mm vs.\ $211$--$236$~mm on E01--E03) and thus has the greatest adaptation headroom}, showing that the benefit is not specific to a single target environment.

\begin{table}[t]
\caption{\textbf{Leave-one-out cross-scene evaluation on MM-Fi Protocol~1.} Each environment is held out in turn as the target}
\label{tab:crossenv}
\begin{center}
\renewcommand{\arraystretch}{1.1}
\begin{tabular}{lccc}
\toprule
\textbf{Target env.} & \textbf{Source} & \textbf{TTVQ-A} & $\boldsymbol{\Delta}$ \\
\midrule
E01 (train: E02,E03,E04) & 236.2 & \textbf{214.5} & $-21.7$ \\
E02 (train: E01,E03,E04) & 211.4 & \textbf{203.7} & $-7.7$  \\
E03 (train: E01,E02,E04) & 222.3 & \textbf{215.3} & $-7.0$  \\
E04 (train: E01,E02,E03)    & 354.0 & \textbf{266.4} & $-87.6$ \\
\midrule
\textbf{Average}         & 256.0 & \textbf{225.0} & $-31.0$ \\
\bottomrule
\end{tabular}
\end{center}
\end{table}

\noindent\textbf{Model efficiency.} Fig.~\ref{fig:sweeps}(a) compares model size and cross-environment accuracy on Protocol~1. SemPose-Fi contains only $0.49\,$M parameters, $43\%$ fewer than HPE-Li ($0.86$\,M), $6.5\times$ fewer than DT-Pose ($3.20$\,M), and $54\times$ fewer than MetaFi++ ($26.52$\,M). Despite its compact size, TTVQ-A achieves the lowest MPJPE ($266.4$~mm) and highest PCK@50 ($59.7\%$) among the compared methods, including GraphPose-Fi ($22.43$\,M). This favorable accuracy--complexity trade-off stems from the lightweight encoder and prediction heads, while the VQ codebooks are maintained as EMA buffers rather than trainable parameters, making SemPose-Fi well suited to edge deployment.

\noindent\textbf{Communication efficiency and robustness.} Fig.~\ref{fig:sweeps}(b) sweeps BSC BER from $0$ to $0.5$ on Protocol~1 (IndexCorrector trained at $\mathrm{BER}=0.05$; $p>0.5$ is symmetric under bit inversion). Starting from $280.3$~mm MPJPE ($54.0\%$ PCK@50) at $\mathrm{BER}=0$ and $275.2$~mm ($56.5\%$) at the trained $\mathrm{BER}=0.05$, IndexCorrector stays within $2$~mm for practical errors ($\mathrm{BER}\le 0.2$: $277.2$~mm, $55.6\%$). Diagnostics rule out codebook collapse: $512/512$ codes are active (perplexity $144.4$), and all-zero indices collapse to $457.4$~mm ($10.1\%$ PCK@50). At $\mathrm{BER}=0.5$, BSC capacity vanishes and MPJPE degrades to $283.7$~mm ($52.6\%$ PCK@50), matching uniform random indices ($283.9$~mm), while PA-MPJPE degrades monotonically ($102.3\to 107.5$~mm; $102.3\to 119.6$~mm on our released checkpoint), confirming active pose transmission for $\mathrm{BER}\le 0.2$ and graceful fallback to the learned pose prior at $\mathrm{BER}=0.5$.

\subsection{Ablation Studies}\label{subsec:ttvqa_ablation}

\noindent\textbf{TTVQ-A component ablation.} Table~\ref{tab:ttvqa_modes} evaluates TTVQ-A against source-free TTA baselines and alternative adaptation modes on Protocol~1. BN-Adapt provides only a modest gain ($354.0\to336.3$~mm), while encoder-only adaptation (GRL-Adapt and AdaPose-SF) becomes unstable as the encoder drifts from the frozen semantic codebook $\mathcal{C}_s$. Conversely, updating $\mathcal{C}_s$ alone causes catastrophic semantic drift ($+95$~mm). Joint co-adaptation of the encoder, $\mathcal{C}_s$, and $\mathcal{C}_e$ achieves $266.4$~mm, outperforming even AdaPose-1pct ($268.8$~mm) despite using zero target pose labels.

\begin{table}[t]
\caption{TTVQ-A comparison and component ablation on MM-Fi Protocol~1 (E01--E03 $\rightarrow$ E04). Zero target labels except AdaPose-1pct; $^\dagger$best at epoch~1 before divergence to 865~mm}
\label{tab:ttvqa_modes}
\centering
\footnotesize
\setlength{\tabcolsep}{3.5pt}
\renewcommand{\arraystretch}{1}
\begin{tabular}{l c l}
\toprule
\textbf{Method / mode} & \textbf{Adapted MPJPE} & \textbf{Behavior} \\
\midrule
Source (no adaptation) & 354.0~mm & -- \\
BN-Adapt~\cite{bnadapt} & 336.3~mm & BN-stat align \\
EfficientFi~\cite{efficientfi} + recon-TTA & 336.1~mm & diverges \\
GRL-Adapt (domain-adv., ours) & 289.9~mm$^\dagger$ & diverges \\
AdaPose-SF~\cite{adapose} & 319.7~mm & diverges \\
AdaPose-1pct~\cite{adapose} & 268.8~mm & oscillates \\
\midrule
$\mathcal{C}_s$ EMA only (enc.\ frozen) & $+$95~mm & catastrophic drift \\
Encoder only ($\mathcal{C}_s$ frz.) & $\approx$ source & no improvement \\
TTVQ-A ($\mathcal{C}_e$ frz., ours) & $\approx$ source & plateau, diverges \\
\textbf{TTVQ-A (joint, ours)} & \textbf{266.4~mm} & \textbf{convergence} \\
\bottomrule
\end{tabular}
\end{table}

\noindent\textbf{Why quantize the environment code?} Although $\mathcal{C}_e$ is never transmitted, its VQ bottleneck is essential for adaptation. {In a single-seed Protocol~1 ablation, replacing $\mathcal{C}_e$} with a continuous $\boldsymbol{Z}_e$ improves source MPJPE from $360.8$ to $317.2$~mm, but substantially weakens test-time adaptation: the final MPJPE increases from $263.8$ to $321.6$~mm, despite the continuous variant starting $43.6$~mm better. Quantization provides a discrete environment representation that can be re-centered to target-site statistics through EMA updates, whereas a continuous $\boldsymbol{Z}_e$ lacks this codebook-level adaptation mechanism. Thus, $\mathcal{C}_e$ serves not as a compression mechanism, but as an \textbf{adaptation interface} that trades some source accuracy for substantially stronger target-site adaptability.

\noindent\textbf{Loss ablation.} Table~\ref{tab:ablation} examines how the disentanglement losses affect representation separation and adaptation. Without $\mathcal{L}_\mathrm{diff}$ and $\mathcal{L}_\mathrm{ct}$, $\Delta_\mathrm{swap}$ is negative ($-0.407$) and TTVQ-A yields negligible improvement ($-0.6\%$). Adding $\mathcal{L}_\mathrm{diff}$ increases $\Delta_\mathrm{swap}$ to $+0.081$ and improves MPJPE by $5.0\%$. In addition, combining it with $\mathcal{L}_\mathrm{ct}$ further increases $\Delta_\mathrm{swap}$ to $+0.300$ and yields the full $24.7\%$ MPJPE reduction ($354.0\to266.4$~mm). This shows that stronger semantic--environment separation is closely associated with more effective label-free adaptation.

\begin{table}[t]
\caption{\textbf{Loss ablation on MM-Fi Protocol~1.} ``Source'' denotes MPJPE before adaptation, and $\Delta$ denotes the relative MPJPE change after TTVQ-A}
\label{tab:ablation}
\begin{center}
\renewcommand{\arraystretch}{1.1}
\begin{tabular}{lccccc}
\toprule
$\mathcal{L}_\mathrm{diff}$ & $\mathcal{L}_\mathrm{ct}$ &
  $\Delta_\mathrm{swap}$ & Source (mm) & Adapted (mm) & $\Delta$ (\%) \\
\midrule
\texttimes & \texttimes & $-0.407$ & 371 & 369 & $-0.6$ \\
\checkmark & \texttimes & $+0.081$ & 365 & 347 & $-5.0$ \\
\checkmark & \checkmark & $+0.300$ & 354 & \textbf{266} & $\boldsymbol{-24.7}$ \\
\bottomrule
\end{tabular}
\end{center}
\end{table}

\begin{figure}[t]
  \centering
  \includegraphics[width=0.42\textwidth]{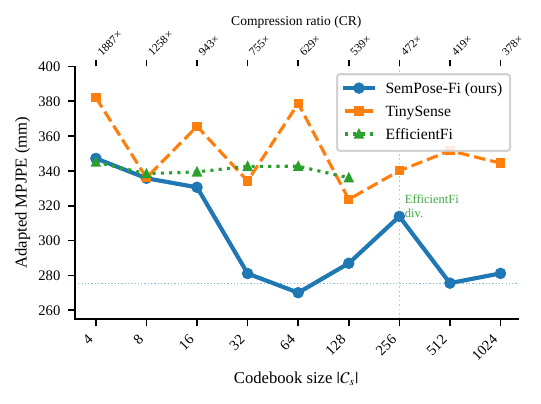}
  \caption{Codebook-size sensitivity on MM-Fi Protocol~1. The top axis shows the corresponding compression ratio.}
  \label{fig:sweeps4}
\end{figure}

\noindent\textbf{Codebook size and compression.} Fig.~\ref{fig:sweeps4} varies $|\mathcal{C}_s|$ from 4 to 1024 on Protocol~1. Small codebooks ($|\mathcal{C}_s|\leq32$) lack sufficient semantic capacity, whereas performance stabilizes for $|\mathcal{C}_s|\geq256$. We choose $|\mathcal{C}_s|=512$, achieving 266.4~mm MPJPE at a $419\times$ compression ratio. More importantly, at comparable codebook sizes, TinySense and EfficientFi remain $60$--$100$~mm worse, while reconstruction-based TTA provides little or unstable improvement. These results show that \textbf{compression alone is insufficient} for cross-environment adaptation. The key is dual-codebook disentanglement, which preserves transferable pose semantics while exposing environment-specific representations for adaptation.

\subsection{Disentanglement Analysis}\label{subsec:disent}
The swap test provides functional evidence of the intended semantic--environment routing. Replacing $\boldsymbol{Z}_e$ with that from a donor scene shifts the reconstruction toward the donor environment, whereas swapping $\boldsymbol{Z}_s$ has little effect. This shows that site-specific propagation is primarily captured by $\mathcal{C}_e$, while $\mathcal{C}_s$ remains largely environment-invariant. Unlike static scene-purity measures, the swap test directly reveals the functional role of each branch.

\begin{figure}[t]
  \centering
  \includegraphics[width=0.9\linewidth]{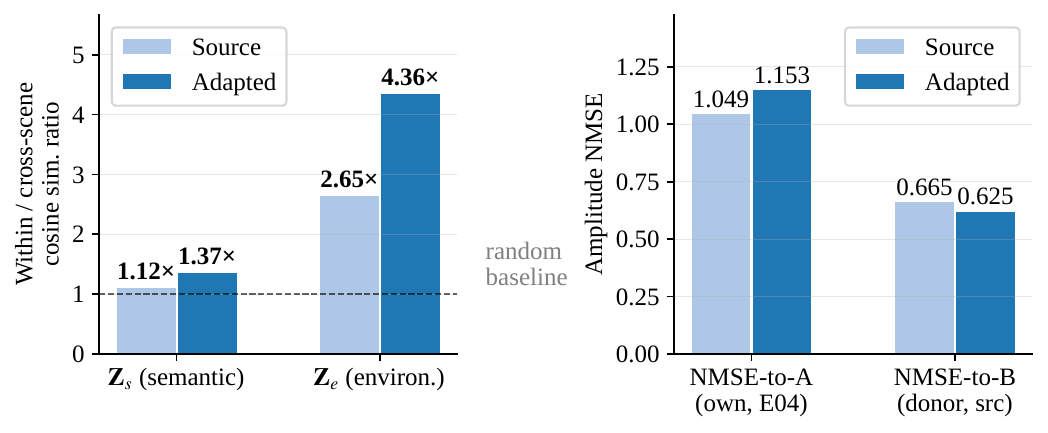}
  \caption{Disentanglement analysis before and after TTVQ-A. Left: scene selectivity of the semantic and environment codes. Right: swap-test reconstruction toward the donor environment.}
  \label{fig:disent_adapt}
\end{figure}

\noindent\textbf{Disentanglement survives adaptation.} A key question is whether co-adapting $\mathcal{C}_s$ compromises its environment invariance. Fig.~\ref{fig:disent_adapt} shows the opposite: after TTVQ-A, the semantic branch remains nearly scene-invariant ($\boldsymbol{Z}_s$: $1.12\times\!\to\!1.37\times$), while the environment branch becomes more scene-selective ($\boldsymbol{Z}_e$: $2.65\times\!\to\!4.36\times$), and the swap gap increases from $+0.38$ to $+0.53$. Thus, TTVQ-A preserves the semantic--environment separation while strengthening the environment-specific role of $\mathcal{C}_e$.

\subsection{On-Device and Wide-Area Deployment}\label{subsec:ondevice}
\begin{figure}[t]
  \centering
  \includegraphics[width=.9\linewidth]{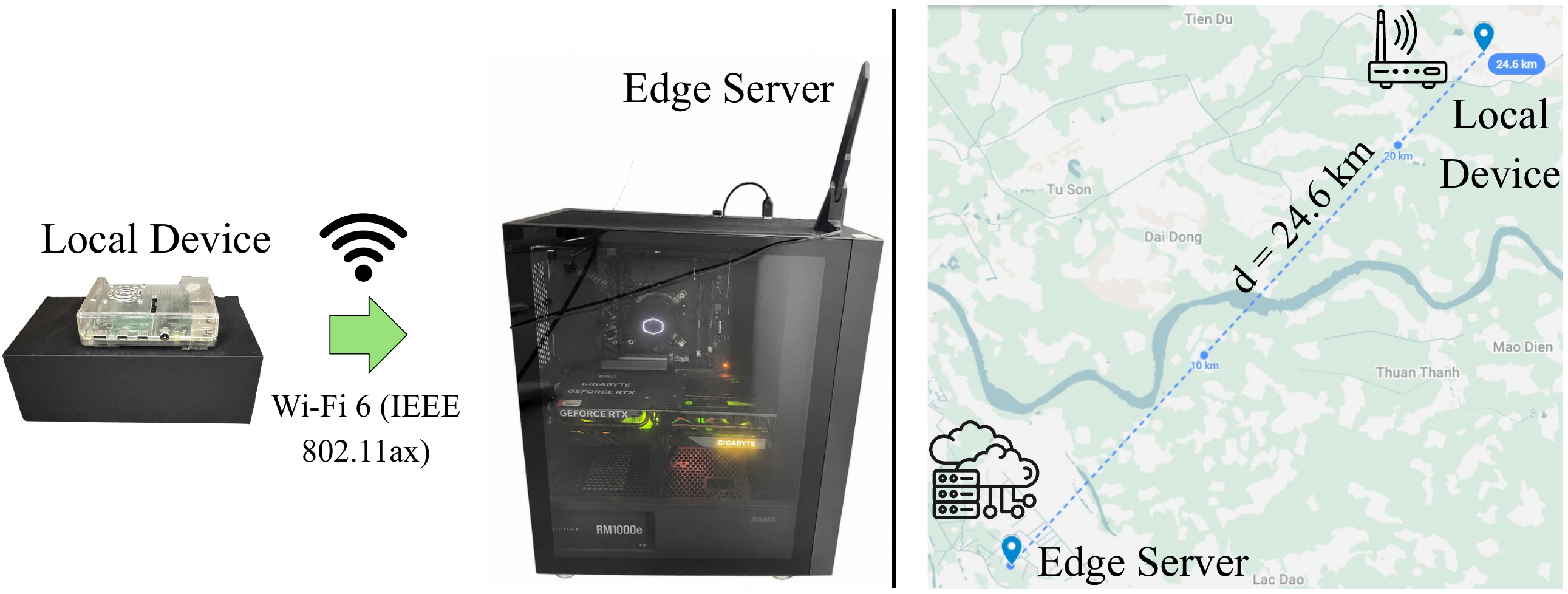}
  \caption{Wide-area evaluation setup. \textbf{Left}: a Raspberry~Pi~4 transmits semantic codeword indices via Wi-Fi~6
(IEEE~802.11ax) to the edge server (RTX-GPU workstation). \textbf{Right}: the two sites are $d{=}24.6$\,km apart in northern Vietnam, with the semantic payload carried over the operator's wide-area network.\vspace{-5pt}}
  \label{fig:setup}
\end{figure}

Under split inference, the edge runs only the encoder and VQ lookup, while the IndexCorrector and pose head run at the server. Both sub-pipelines are exported to ONNX, with latency averaged over $200$ runs. As shown in Table~\ref{tab:ondevice}, SemPose-Fi runs at $6.85$\,ms (146\,fps) on a Raspberry~Pi~4, $14.5\times$ faster than our DT-Pose~\cite{dtpose} re-implementation, while requiring $1.6\times$ less RAM and $10\times$ less model storage. Even at $600$\,MHz on a single core, inference remains real-time at $24$\,fps, demonstrating feasibility on resource-constrained edge devices.

\begin{table}[t]
\caption{On-device inference (ONNX Runtime, $B{=}1$) and TTVQ-A costs (PyTorch CPU, batch 8, 20 epochs, 4{,}158 frames). RAM/Disk = peak RSS / ONNX size. $^\S$Server 32-core CPU}
\label{tab:ondevice}
\begin{center}
\renewcommand{\arraystretch}{1.1}
\setlength{\tabcolsep}{4pt}
\begin{tabular}{lcrrc}
\toprule
\textbf{Platform} & \textbf{Full inf.} & \textbf{Adapt} & \textbf{Adapt} & \textbf{RAM\,/\,Disk} \\
 & (ms\,/\,fps) & step\,(ms) & 20-ep & (MB) \\
\midrule
Server (RTX~4070)            & 0.9\,/\,1{,}081 & \textbf{11}$^\S$ & \textbf{2\,min} & 11.3\,/\,1.79 \\
RPi~4, 4 cores               & 6.85\,/\,146    & 394              & 1.1\,hrs          & 55.9\,/\,1.79 \\
RPi~4, 1 core, 1.8\,GHz      & 14.7\,/\,68     & 871              & 2.5\,hrs          & 55.9\,/\,1.79 \\
RPi~4, 1 core, 600\,MHz      & 41.1\,/\,24     & 2{,}379          & {6.9\,hrs}          & 55.9\,/\,1.79 \\
DT-Pose~\cite{dtpose}, RPi~4 & 99.3\,/\,10     & --               & --              & 90.8\,/\,17.82 \\
\bottomrule
\end{tabular}
\end{center}
\end{table}

\noindent\textbf{Adaptation cost.} TTVQ-A runs asynchronously offline: 20 epochs over $4{,}158$ target frames ($\approx 2.3$\,min CSI at 30\,Hz) take $1.1$\,hrs on a 4-core Pi~4 and $2$\,min on the server (Table~\ref{tab:ondevice}). Only $1.37$\,MB of weights are updated, with a one-time 0.25\,MB $\mathcal{C}_s$ sync (0.13\,MB embeddings plus EMA statistics), while raw CSI and $\mathcal{C}_e$ stay local.

\noindent\textbf{Wide-area split inference.} In Fig.~\ref{fig:setup}, we deploy SemPose-Fi across two sites 24.6\,km apart over Wi-Fi~6 and a ${\sim}47$\,Mbps WAN. Split inference transmits \textbf{193\,B}/frame vs.\ 41\,KB raw CSI ($213\times$ measured reduction, Table~\ref{tab:ota}), exceeding the 98\,B bit-packed payload of Eq.~\eqref{eq:cr} ($419\times$) due to 16-bit alignment and headers.

Table~\ref{tab:ota} further shows that server-side processing adds only $0.36$\,ms per frame, supporting high multi-client scalability. On the tested latency-dominated WAN (${\sim}50$\,ms each way), compression does not substantially reduce single-client RTT. The main benefit is reducing uplink traffic and increasing payload-limited capacity on shared or constrained links. Thus, split inference is primarily a \emph{communication and deployment} design rather than a latency optimization: raw CSI and the environment code remain on-device, while the server receives only compact semantic indices for pose inference.

\begin{table}[t]
\caption{Wide-area deployment over a $24.6$\,km link with Wi-Fi~6 (Fig.~\ref{fig:setup}). $^\dagger$Includes server compute (end-to-end $=$ edge $+$ RTT)}
\label{tab:ota}
\centering\small
\setlength{\tabcolsep}{4pt}
\begin{tabular}{lccc}
\toprule
 & \textbf{Local-only} & \textbf{Split (ours)} & \textbf{Server-only} \\
\midrule
Payload / frame            & 0\,B     & \textbf{193\,B} & 41{,}059\,B \\
Compression                & --       & {\textbf{213$\times$}} & 1$\times$ \\
Edge compute (ms)          & 6.85     & 5.03 & $<$0.1 \\
Server compute (ms)        & --       & 0.36 & 0.92 \\
Network RTT{$^\dagger$} (ms)           & 0        & 99.6 & 106.6 \\
End-to-end (ms)            & \textbf{6.85} & 104.6 & 106.7 \\
\midrule
Throughput           & 146\,fps & 10\,fps & 9\,fps \\
Req. Bandwidth       & 0        & \textbf{15\,kbps}& 3\,Mbps \\
\bottomrule
\end{tabular}
\end{table}

\section{Conclusion}\label{sec:conclusion}
We presented SemPose-Fi, a semantic communication framework that jointly addresses cross-environment generalization and communication efficiency in Wi-Fi HPE. Following the principle of \emph{separating what changes and transmitting what matters}, SemPose-Fi employs dual VQ codebooks to disentangle transferable pose semantics from environment-specific propagation. TTVQ-A enables label-free adaptation at unseen sites using unlabeled CSI while keeping the server-side pose decoder frozen. Our theoretical analysis establishes a theoretical connection between disentanglement and cross-environment generalization for cross-environment generalization and characterizes the accuracy implications of semantic-only transmission. Extensive experiments across three protocols demonstrate superior cross-environment pose-estimation accuracy with only $0.49$\,M parameters, up to a 25\% error reduction relative to the unadapted model, and robustness to practical bit errors ($\mathrm{BER}\leq 0.2$). SemPose-Fi achieves $146$\,fps on a Raspberry~Pi~4, while a 24.6-km WAN deployment demonstrates a wire payload of only  $193$\,B/frame ($213\times$ reduction) at $10$\,fps. These results demonstrate the potential of semantic communication for scalable, communication-efficient Wi-Fi sensing across heterogeneous environments.


\newpage
\balance
\bibliographystyle{IEEEtran}
\bibliography{references}

\end{document}